\documentclass[aps,prb,preprint,groupedaddress]{revtex4-2}

\usepackage{graphicx}
\usepackage{epstopdf}  
\usepackage{subcaption}  
\usepackage{amsmath}

\begin{document}

\title{Phase-Gated Parallel Valley Excitation and Coherent Absorption Switching via Quantum Interference}

\author{Ling-Jie Lyu}
\email[]{lingjielv@zjxu.edu.cn}
\author{Yu Zhang}
\author{Yue-Ying Qi}
\affiliation{Jiaxing University, College of Mechanical Engineering, Jiaxing 314001, China}

\date{\today}

\begin{abstract}
All-optical control of valley degrees of freedom offers a promising route to petahertz-speed information processing. 
We reveal that the optical phase governing one- and two-photon quantum interference simultaneously gates the optical coherent absorption and the valley polarization.
This enables coherent fan-out of information from the optical phase to two degrees of freedom---the optical amplitude and the valley polarization.
The coupled light--valley switching decouples the $K$ and $K^{\prime}$ valleys, so that two counter-rotating bichromatic fields can address them separately and form two parallel, crosstalk-free channels. 
These two bit channels are intrinsically integrated in a shared atomic-scale monolayer without device-by-device stacking, relaxing the spatial-footprint constraint of future integrated valleytronic devices.
We establish a light--valley interface for multi-degree-of-freedom integration, providing a phase-programmable pathway to valley-multiplexed routing and two-bit parallel processing.
\end{abstract}

\maketitle

\section{INTRODUCTION}\label{sec1}

Conventional electronics faces two fundamental limits: how small a charge bit can be localized, bounded by the Heisenberg uncertainty principle, and how fast it can be switched, bounded by the speed limits of charge transport and device bandwidth.
Owing to broken spatial inversion symmetry, Bloch electrons in the energy-degenerate $K/K^{\prime}$ valleys of graphene-like materials exhibit Berry curvatures of opposite sign, giving rise to valley-contrasting optical selection rules \cite{Schaibley}. 
Each of the two distinguishable valleys can be used to encode and process information, together forming the two-bit configurations (00, 01, 10, 11). 
This intrinsic two-bit encoding, combined with its unique optical response, positions the valley as a promising information carrier beyond charge and spin for petahertz-speed information processing \cite{RXu}.
Recent experiments have demonstrated valley manipulation in two-dimensional materials using intense terahertz waves \cite{Langer}. 
To date, a variety of optical approaches have been reported for valley manipulation. 
In the resonant regime, selective valley excitation has been proposed not only with circularly polarized light \cite{HZeng, Sharma} but also with linearly polarized light alone \cite{LingJ} and with delayed cross-polarized pulse sequences \cite{Sharma2, Gucci}. 
In the nonresonant regime, matching precisely tailored laser waveforms to the material symmetry plays a key role in valley control, as demonstrated by studies employing linearly polarized asymmetric pulses \cite{JimG2, Hashmi, Gopalan}, clover-shaped pulses \cite{JimG, Tyulnev}, and chirality pulses \cite{Nematollahi, WHe}.
In addition, magnetic fields have also been used to manipulate valley polarization \cite{Pratley, YWu1}.
These studies have explored ultrafast valley manipulation within the decoherence time \cite{HBai} and uncovered rich physics in ultrafast light--valley interactions.

However, existing schemes have primarily focused on generating valley polarization and valley currents, without establishing a direct link between transition absorption and the valley degree of freedom \cite{Goh, YWu}. 
Consequently, photonic and valleytronic devices remain difficult to integrate hybridly, and the intrinsic parallel-operation capability of the two valley-encoded bit channels remains unexploited \cite{XMi, Samkharadze}.
Our previous work \cite{LingJ} showed that resonant valley polarization can be achieved with a bichromatic field without circularly polarized light. 
However, that scheme controls valley polarization only and does not establish a coherent link between the optical switch and the valley switch \cite{Pawowski, CLi}. 
In this paper, by exploiting quantum interference between one- and two-photon pathways \cite{Driel} under strong-field driving on an ultrafast timescale, we demonstrate that switching the resonant light--valley energy transfer no longer requires tuning the laser frequency or intensity: it can be gated by the optical phase alone.
The optical phase thus simultaneously governs the coherent absorption and the valley polarization, establishing coherent control of both optical and valley switches.
The coupled light--valley switching achieves multi-degree-of-freedom fan-out, in which optically encoded information is transferred from the optical phase to optical amplitude (absorption) and valley polarization.
Due to their orthogonal optical responses, the two bits encoded by the $K/K^{\prime}$ valleys form two parallel, crosstalk-free channels, compatible with two counter-rotating bichromatic fields.
Interestingly, the two valleys, distinct in momentum space, are delocalized in real space, overlapping in two dimensions.
This means that the carriers of the two bit channels are intrinsically integrated in a shared atomic-scale space of a monolayer without device-by-device accumulation, thereby circumventing the additional spatial scaling penalty that would otherwise accompany capacity doubling in future highly integrated valleytronic devices.
This work establishes a new operation paradigm for light--valley information transduction and coherent routing, with potential applications in petahertz-speed information processing and storage.

\section{Methods}\label{sec2}

\begin{figure}[htbp]
\centering
\begin{subfigure}[b]{0.5\textwidth}
    \centering
    \includegraphics[width=\textwidth]{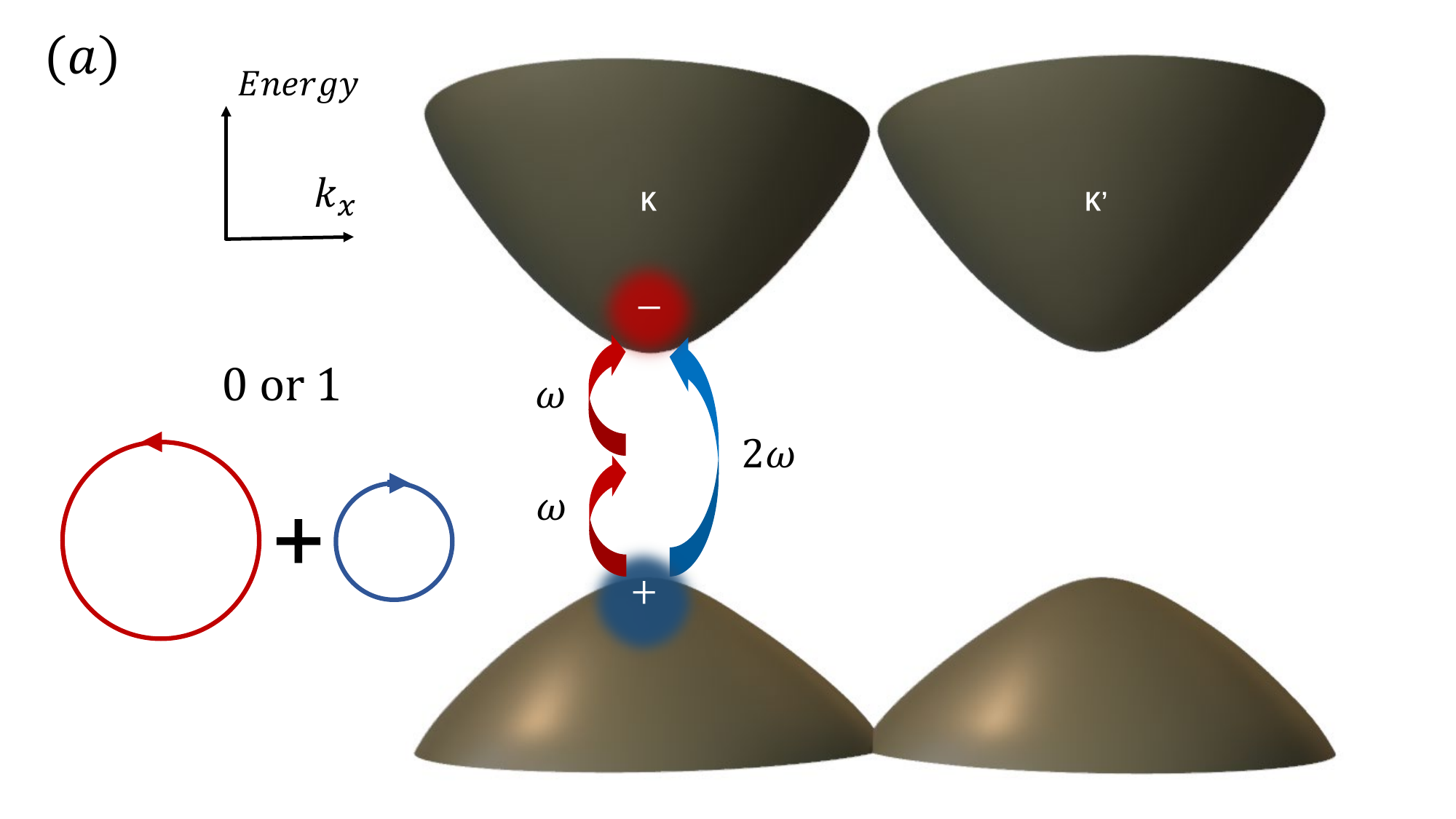}
\end{subfigure}
\begin{subfigure}[b]{0.5\textwidth}
    \centering
    \includegraphics[width=\textwidth]{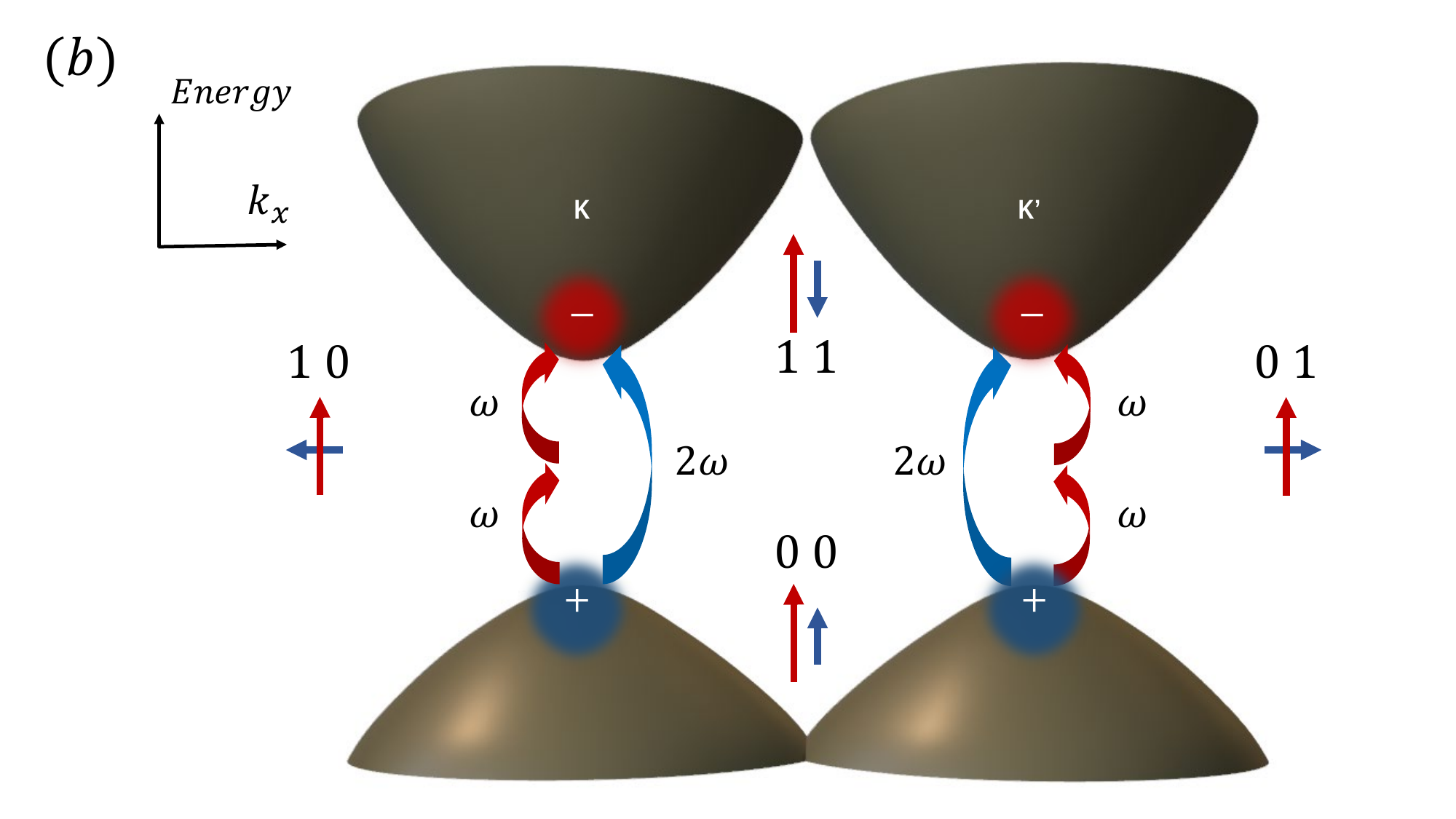}
\end{subfigure}
\caption{Schematic of phase-gated quantum interference enabling dual optical and valley switches and parallel two-channel information fan-out. (a) Single-channel scheme driven by the $K$-addressing field. The red and blue circles with arrows represent the two counter-rotating circularly polarized components of the two-color field. (b) Two-channel parallel scheme driven by the composite field. The red and blue arrows denote the linearly polarized components of the composite field with relative phases as specified.}
\label{Fig1}
\end{figure}

We employ semiconductor Bloch equations (SBEs) in Wannier gauge to numerically simulate the electron ultrafast dynamics in monolayer hexagonal boron nitride (hBN) \cite{LingJ, Silva, Yupeng}. 
The SBEs in the Wannier gauge are derived from the time-dependent Schr\"{o}dinger equation within the independent-electron and dipole approximations.
The electronic structure of monolayer hBN is obtained from first-principles calculations using the Vienna Ab initio Simulation Package (VASP) \cite{Kresse}, and maximally localized Wannier functions are constructed with WANNIER90 \cite{Mostofi} to represent the Hamiltonian in the Wannier gauge.
A two-band model comprising the lowest conduction band and the highest valence band is adopted, with the valence band initially fully occupied.
We employ the improved Euler method to time-evolve the SBEs in the density-matrix formulation
\begin{equation}
i \frac{\partial \rho^{(W)\boldsymbol{k}_0}}{\partial t} = \left[ H^{(W)\boldsymbol{k}}, \rho^{(W)\boldsymbol{k}_0} \right], 
\end{equation}
where, $\boldsymbol{k}=\boldsymbol{k}_{0}+\boldsymbol{A}(t)$, $\boldsymbol{k}_{0}$ is
the initial crystal momentum and $\boldsymbol{A}(t)$ is the vector potential of the laser field. 
$H_{ln}^{(W)}$ is the Hamiltonian matrix in the Wannier gauge. 
Following the approach of previous works \cite{LingJ, Yupeng}, the matrix of the position operator is neglected.

To incorporate a dephasing time $T_2$, the density matrix is transformed to the Hamiltonian gauge at each time step $\delta t$ in the evolution
\begin{equation}
\rho^{(H)\boldsymbol{k}_0} = U^{\boldsymbol{k}\dagger}\rho^{(W)\boldsymbol{k}_0}(\boldsymbol{k}, t)U^{\boldsymbol{k}},
\end{equation}
where \(U^{\boldsymbol{k}}\) is the unitary matrix that diagonalizes \(H^{(W)\boldsymbol{k}}\). The off-diagonal elements of the density matrix are then updated as follows,
\begin{align}
\rho_{cv}^{(H)\boldsymbol{k}_0}(t+\delta t) &= \rho_{cv}^{(H)\boldsymbol{k}_0}(t) e^{-\delta t/T_2}, \\
\rho_{vc}^{(H)\boldsymbol{k}_0}(t+\delta t) &= \rho_{vc}^{(H)\boldsymbol{k}_0}(t) e^{-\delta t/T_2}.
\end{align}
Here, the subscripts \(c\) and \(v\) are band indices in the Hamiltonian-gauge basis, labeling the conduction and valence bands, respectively. 
Thus, \(\rho_{cc}\) and \(\rho_{vv}\) represent the electron populations in the conduction and valence bands. 
Throughout this work we use $T_2=20$~fs, and atomic units are used unless indicated.

\begin{figure}[htbp]
\centering
\begin{subfigure}[b]{0.5\textwidth}
    \centering
    \includegraphics[width=\textwidth]{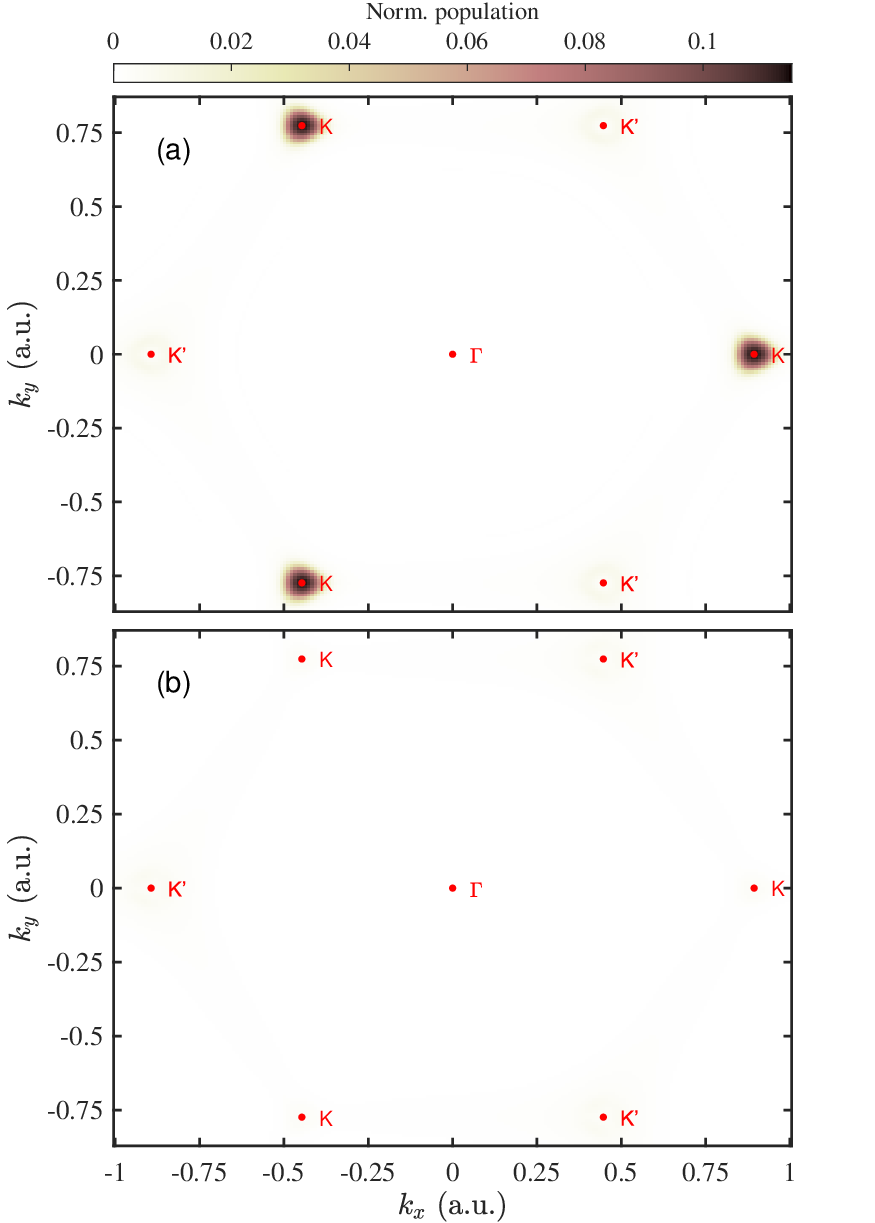}
\end{subfigure}
\begin{subfigure}[b]{0.5\textwidth}
    \centering
    \includegraphics[width=\textwidth]{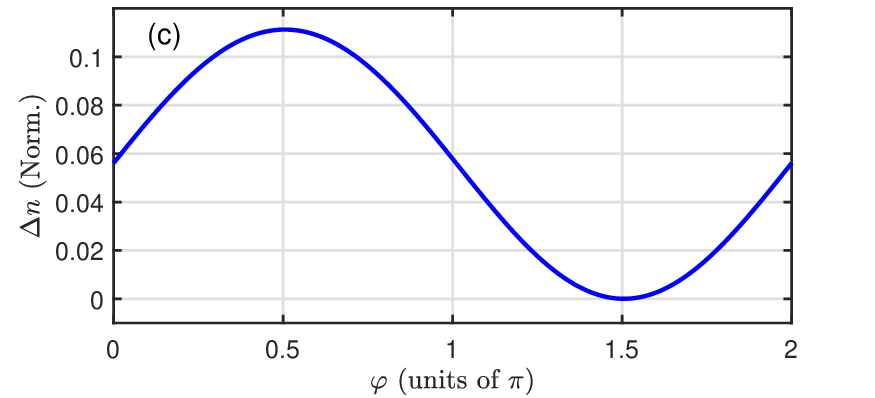}
\end{subfigure}
\caption{(a) and (b) show the electron populations in the hBN conduction band after the pulse for relative phases $\varphi = 0.5 \pi$ and $1.5 \pi$, respectively. 
The red dots and letters mark the high-symmetry points in the hexagonal Brillouin zone. 
The populations are normalized over the two bands at every $k$ point.
(c) shows the valley population imbalance as a function of the relative phase.}
\label{Fig2}
\end{figure}

\section{RESULTS AND DISCUSSION}\label{sec3}

Figure \ref{Fig1}(a) illustrates the schematic of phase-gated valley excitation and coherent absorption switching via quantum interference. 
Figure \ref{Fig2} shows the conduction-band population in hBN after the pulse under normal incidence of a $K$-addressing field, i.e., a counter-rotating two-color circularly polarized field given by
\begin{equation}
\begin{aligned}
\boldsymbol{F}(t)=&f(t)\{[F_{\omega}\cos(\omega t)+F_{2\omega}\cos(2\omega t+\varphi)]\boldsymbol{\hat{x}}\\
&+[F_{\omega}\cos(\omega t-\frac{\pi}{2})+F_{2\omega}\cos(2\omega t+\frac{\pi}{2}+\varphi)]\boldsymbol{\hat{y}}\},
\end{aligned}
\end{equation}
where $f(t)$ is a sinusoidal envelope.
Here, the frequency $2\omega=6.2$ eV is equal to the bandgap of hBN, and $F_{\omega}=3.0\times10^{-3}$~a.u., $F_{2\omega}=2.0\times10^{-4}$~a.u., a set of parameters yielding optimal interference contrast, are fixed throughout.
When the relative phase is $\varphi=0.5\pi$, the $K$ valley is selectively excited, as shown in Fig.~\ref{Fig2}(a), thereby encoding the bit value ``1''.
The valley asymmetry is defined as 
\begin{equation}
P=\frac{n_{K}-n_{K^{\prime}}}{n_{K}+n_{K^{\prime}}}, 
\end{equation}
where $n_{K}$ and $n_{K^{\prime}}$ are the conduction-band populations at the $K/K^{\prime}$ points. 
The valley asymmetry reaches $94\%$ in this result, and it can approach $100\%$ when a long $T_2$ is adopted. 
Both the right-circularly polarized fundamental and the left-circularly polarized second harmonic selectively excite the $K$ valley, and the constructive interference between the two transition pathways leads to enhanced coherent absorption at this valley. 
When the relative phase is $\varphi=1.5\pi$, neither valley is excited, as shown in Fig.~\ref{Fig2}(b), thereby encoding the bit value ``0''. 
In this case, coherent absorption is almost completely suppressed, the resonant channel is closed, and the material becomes transparent to this laser. 
The conduction-band populations after each optical cycle, not merely those at the final recording instant, are inspected and are found to remain low in the latter case.

These calculations reveal a novel perspective: without any pretreatment of the material, photon resonant absorption can be gated solely by the phase, offering an advantage over frequency- and intensity-based gating.
As a result, the gating of coherent-absorption switching and valley-polarization switching is unified into the same parameter $\varphi$.
This implies that the phase intrinsically links the optical and valley degrees of freedom: enhanced coherent absorption transfers energy from the optical field to the valley, setting the valley bit to 1 and turning the optical channel off; suppressed coherent absorption retains the energy in the optical field, setting the valley bit to 0 and turning the optical channel on.
Without additional valley detection, the information is immediately encoded into light.
More importantly, it constitutes a coherent fan-out of information across degrees of freedom---from the optical phase to both the optical amplitude (absorption) and the valley polarization.
This makes the phase not merely a dual switch, but a coherent information-routing parameter that simultaneously processes two coupled outputs.

As clarified in published works \cite{Driel, Fortier}, the relative phase of the laser controls the quantum phase of the transition pathways, and the interference term of the transition probability $\propto \sin\varphi$ is a sinusoidal function. 
Since the contrast of the optical signal in experiments depends not on the relative valley asymmetry but on its absolute value, i.e., the difference in conduction-band populations between the two valleys, we define this difference as the valley population imbalance, $\Delta n= (n_K - n_{K^{\prime}})$. 
As shown in Fig.~\ref{Fig2}(c), the valley population imbalance as a function of the relative phase is a sinusoidal curve with typical interference characteristics. 
This phase-controlled valley population imbalance exhibits near-unity contrast, with a maximum at $0.5\pi$ and a minimum at $1.5\pi$. 
This is the encoding mapping from an analog control parameter to digital logic states, making it an ideal prototype for mixed-signal processing \cite{SAng, YZhang}.

When both color components of the field have their polarization handedness reversed, the vector expression is 
\begin{equation}
\begin{aligned}
\boldsymbol{F}'(t)=&f(t)\{-[F_{\omega}\cos(\omega t+\varphi_0)+F_{2\omega}\cos(2\omega t+\varphi'+2\varphi_0)]\boldsymbol{\hat{x}}\\
&+[F_{\omega}\cos(\omega t-\frac{\pi}{2}+\varphi_0)+F_{2\omega}\cos(2\omega t+\frac{\pi}{2}+\varphi'+2\varphi_0)]\boldsymbol{\hat{y}}\}.
\end{aligned}
\end{equation}
Here, the relative phase is denoted by $\varphi'$, and $\varphi_0$ denotes the phase difference between the beams in Eq. (5) and Eq. (7), which we term the inter-channel phase. 
When the driving light is the laser represented by Eq. (7), it is the \(K^{\prime}\) valley that participates in the resonance.
The conduction-band electron populations after irradiation by this beam are mirror images of those in Fig.~\ref{Fig2}(a) and (b), reflected about the $k_y$ axis, and are therefore not shown.
In our scheme, photonic information can be encoded into either the $K$ or $K^{\prime}$ valley, unlike the reported schemes that use both valleys simultaneously.
Therefore, this unlocks the potential of two-bit encoding in hBN.

\begin{figure}[htbp]
\centering
\includegraphics[width=0.6\textwidth]{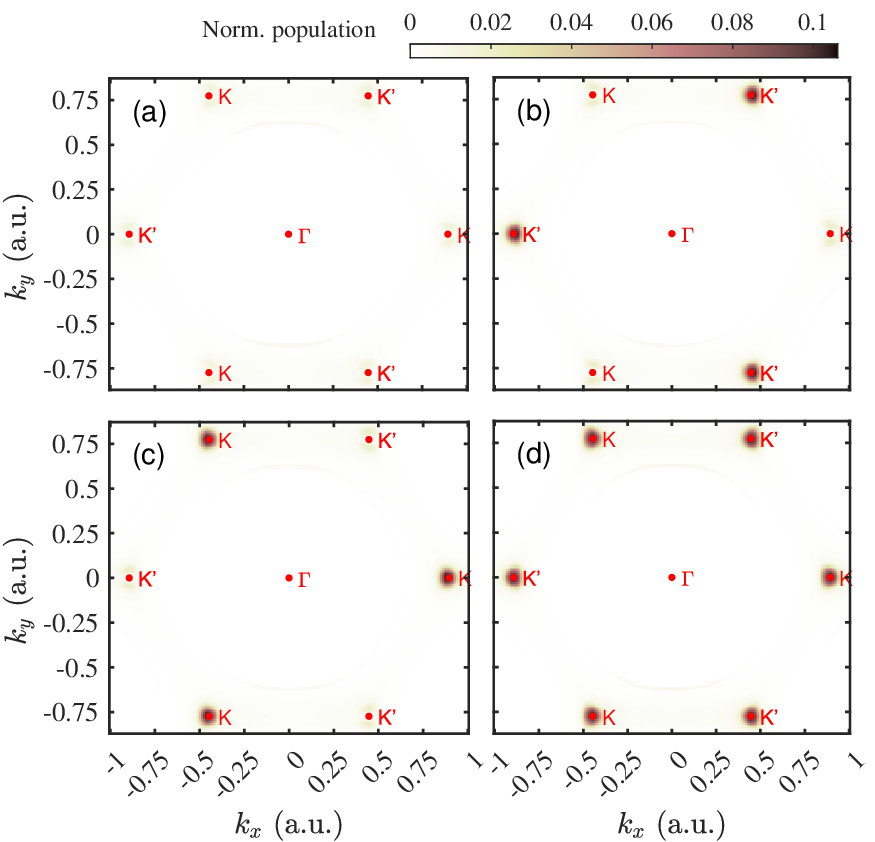}\\[0cm]
\includegraphics[width=0.6\textwidth]{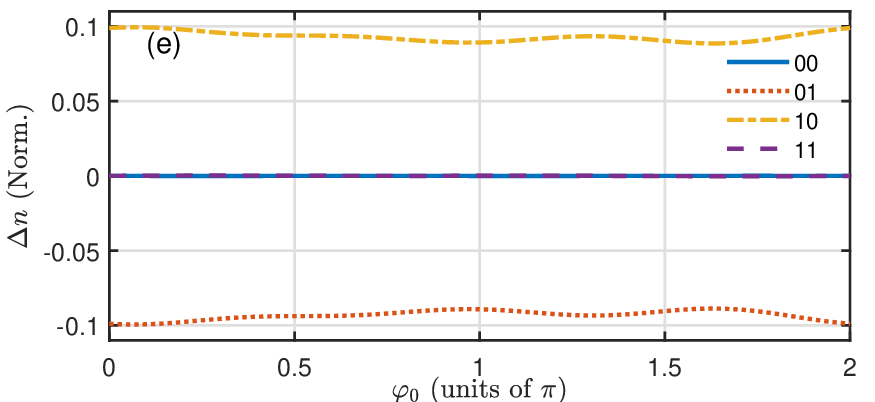}
\caption{(a)-(d) show the electron populations in the hBN conduction band after the composite field with $\varphi_0=0$, for relative phases ($\varphi$, $\varphi'$) are (1.5$\pi$, 1.5$\pi$), (1.5$\pi$, 0.5$\pi$), (0.5$\pi$, 1.5$\pi$), and (0.5$\pi$, 0.5$\pi$), respectively. 
(e) shows the valley population imbalance as a function of the inter-channel phase $\varphi_0$.
The four bit configurations 00, 01, 10, and 11 correspond, respectively, to parameters in panels (a)-(d). This figure shows that robust parallel operation does not require inter-channel phase locking.}
\label{Fig3}
\end{figure}

Owing to the nonlocality of Bloch electrons, the electrons in the two valleys are spatially overlapped in two dimensions. 
Consequently, in devices, the two valley-based channels can share the same spatial region, which provides an intrinsic integration advantage.
This naturally raises the question of whether the two spatially overlapped channels can enable crosstalk-free parallel manipulation.
Our quantum interference scheme provides an affirmative answer. 
In the simulations, we simultaneously irradiate the material with the two beams in Eq. (5) and Eq. (7). Their superposition $\boldsymbol{F}(t)+\boldsymbol{F}'(t)$ is hereafter referred to as the composite field.
When the relative phases ($\varphi$, $\varphi'$) of the two beams are (1.5$\pi$, 1.5$\pi$), (1.5$\pi$, 0.5$\pi$), (0.5$\pi$, 1.5$\pi$), and (0.5$\pi$, 0.5$\pi$), the final conduction-band populations are shown in Figs.~\ref{Fig3}(a)--(d), respectively. 
The four valley-polarized states in these panels encode the two-bit configurations 00, 01, 10, and 11, respectively.
This indicates that the two relative phases each have their own addressing capability, with $\varphi$ controlling the occupation of the $K$ valley and $\varphi'$ controlling that of the $K^{\prime}$ valley.

In extending from one bit to two bits, the form of the driving laser does not actually become more complex but is instead simplified. 
We note that the superposition of two counter-rotating circularly polarized fields is a linearly polarized field.
Accordingly, the composite field constitutes a linearly polarized bichromatic field, which lacks chirality.
Taking $\varphi_0=0$ as an example, 
\begin{equation}
\begin{aligned}
\boldsymbol{F}(t)+\boldsymbol{F}'(t)=f(t)\Big\{&
2F_{2\omega}\sin\frac{\varphi'-\varphi}{2}\sin\Big(2\omega t+\frac{\varphi+\varphi'}{2}\Big)\boldsymbol{\hat{x}}\\
&+\Big[2F_{\omega}\sin(\omega t)
-2F_{2\omega}\cos\frac{\varphi'-\varphi}{2}\sin\Big(2\omega t+\frac{\varphi+\varphi'}{2}\Big)\Big]\boldsymbol{\hat{y}}\Big\}.
\end{aligned}
\end{equation}
The fundamental component is polarized exclusively along $\boldsymbol{\hat{y}}$, while the second-harmonic component makes an angle $(\varphi'-\varphi)/2$ with it.
In the special cases $\varphi=\varphi'$ and $\varphi'=\varphi+\pi$, the composite field reduces to a parallel-polarized and an orthogonally polarized bichromatic field, respectively.
Programming the two relative phases to the four bit configurations yields the state-programmed composite fields,
\begin{equation}
\begin{aligned}
&\boldsymbol{F}_{00}(t)=2f(t)\left[F_{\omega}\sin(\omega t)+F_{2\omega}\cos(2\omega t)\right]\boldsymbol{\hat{y}},\\
&\boldsymbol{F}_{01}(t)=2f(t)\left[F_{2\omega}\sin(2\omega t)\,\boldsymbol{\hat{x}}+F_{\omega}\sin(\omega t)\,\boldsymbol{\hat{y}}\right],\\
&\boldsymbol{F}_{10}(t)=2f(t)\left[-F_{2\omega}\sin(2\omega t)\,\boldsymbol{\hat{x}}+F_{\omega}\sin(\omega t)\,\boldsymbol{\hat{y}}\right],\\
&\boldsymbol{F}_{11}(t)=2f(t)\left[F_{\omega}\sin(\omega t)-F_{2\omega}\cos(2\omega t)\right]\boldsymbol{\hat{y}}.
\end{aligned}
\end{equation}
For the states 00 and 11, the field is parallel-polarized, pointing in the same direction for 00 and in opposite directions for 11. 
For the states 01 and 10, the field is orthogonally polarized, with opposite orientations of their $x$-components.
Notably, the four configurations correspond to four distinct polarization geometries of the driving field, each naturally visualized as a pair of arrows, as illustrated in Fig.~\ref{Fig1}(b).

Further calculations demonstrate the feasibility of asynchronous operation between the two channels when the two bits are parallel. 
Figure~\ref{Fig3}(e) shows the valley population imbalance as a function of the inter-channel phase $\varphi_0$. 
We observe that, as the phase varies, the valley population imbalance for the 00 and 11 configurations remains nearly unchanged, and that for the 01 and 10 configurations retains a relatively high absolute value with only slight fluctuations. 
Similar results are obtained when the relative time delay between the two valley-addressing beams is varied. 
Under the present computational conditions, this suggests that robust parallel operation does not require inter-channel phase locking.
This is surprising, because the two valley-parallel operations can be asynchronous and can even operate at different clock frequencies. 
From the perspective of the linearly polarized bichromatic field, the inter-channel phase governs the correlated rotation of the polarization angles of the two color components.

From an application perspective, the four configurations constitute a phase-programmable all-optical demultiplexer for two-bit parallel routing: each relative phase simultaneously determines which valley carries the bit and whether its channel absorbs, so both bits are read out directly from the transmitted intensities of the two write beams---writing and reading share the same pulse, with no valley-resolved detector required.
The same device can further operate as a reconfigurable logic gate: taking the two relative phases as inputs and the total absorbed power of the composite field---whose four configurations take distinct values in the approximate ratio $0{:}1{:}1{:}2$---as the output, a low (high) threshold directly evaluates the OR (AND) function of the two stored bits, while complementary thresholds yield the universal NAND/NOR gates.
Two-bit logic is thereby evaluated in the same monolayer that stores the bits, and the gate function can be switched cycle by cycle simply by reprogramming the phases, without any dedicated gate device.
Incorporating a helicity-resolved probe would extend this scheme to two-bit functions outside the linearly separable set, such as XOR, pointing toward a complete, reconfigurable all-optical valley logic.
Both the predicted switching and this extended readout could be verified by valley-resolved transient absorption or angle-resolved photoemission spectroscopy \cite{Beyer2019,Li2025}, defining a concrete experimental target for phase-programmable valley multiplexing.
Benefiting from the shared atomic-scale footprint of the two channels, such routing and gating double the information capacity within a single monolayer without additional spatial overhead.

\begin{figure}[htbp]
\centering
\includegraphics[width=0.6\textwidth]{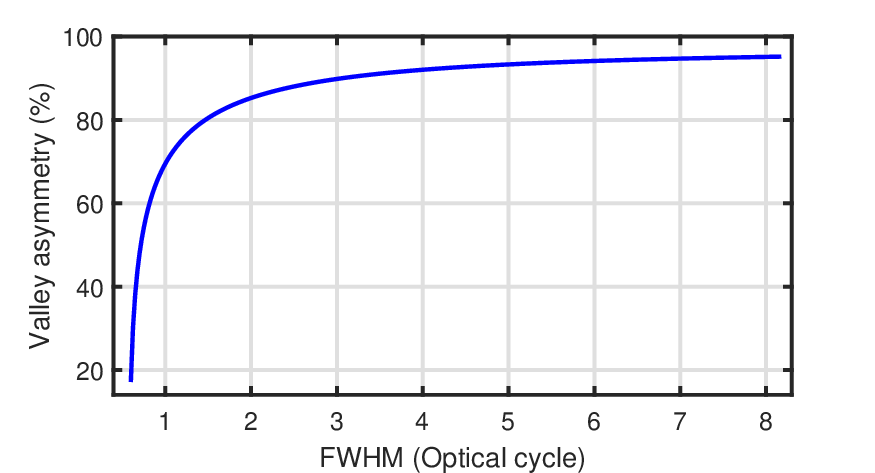}
\caption{The valley asymmetry as a function of the FWHM of the valley-addressing beam.}
\label{Fig4}
\end{figure}

Compared with the lasers employed in nonresonant schemes, the laser wavelength in resonant schemes is much shorter. 
Whether resonant schemes can achieve faster valley manipulation therefore hinges on a key question from a theoretical standpoint: whether multi-cycle accumulation is a necessary condition for the interference mechanism in strong-field resonance.
We continuously shorten the full width at half maximum (FWHM) of the valley-addressing beam and observe how the valley asymmetry varies.
As shown in Fig.~\ref{Fig4}, the valley asymmetry begins to decay rapidly only when the FWHM is compressed to less than one optical cycle of the fundamental ($\sim$1.3 fs). 
This implies that the quantum interference between transition pathways is completed within a single cycle. 
It is therefore inferred that the matching between the spin angular momentum of the laser and the valley is an ultrafast process, and that this selection rule does not rely on multi-cycle accumulation but rather on the matching between the instantaneous waveform within a cycle and the symmetry of the Bloch wavefunction of valley electrons.

The ultrashort pulse endows the electrons with good temporal coherence within the pulse, while the ultrahigh peak power provides a high instantaneous excitation probability. 
The combination of these two factors causes the quantum interference to originate mainly from a single complete interference cycle, making multi-cycle accumulation unnecessary. 
This is an important distinction between strong-field and weak-field resonance \cite{Wismer}. 
Consequently, the strong-field interference mechanism compresses the timescale of valley coherent control to about 1 fs, which to our knowledge is the current limit. 
This suggests that parallel two-bit valley devices can operate at clock frequencies in the petahertz regime.

Compression in the time domain corresponds to broadening in the frequency domain. 
Compared with long pulses, few-cycle and even single-cycle pulses have a broader matching window between photon energy and bandgap. 
In other words, the gating of photon energy as a resonance switch becomes relaxed. 
However, on ultrashort timescales, the pulse waveform is particularly important for coherent control. 
Therefore, phase becomes a stringent gating parameter in strong-field coherent control.

Finally, it is instructive to position our scheme within the history of quantum coherent control. Since the seminal proposal of steering atomic and molecular reaction branching ratios \cite{BrumerShapiro} and the first experimental demonstration of coherently controlled population transfer in atoms \cite{ChenElliott}, interference between quantum pathways has matured into a general paradigm for controlling light--matter interactions \cite{Fortier, Xing}. 
Our work extends this paradigm in two respects. 
First, we extend the object of quantum-interference control from chemical reaction direction and photocurrent to two-bit valley states.
Second, rather than controlling a material response, the present scheme gates dissipation itself, namely the coherent absorption of the driving field, with the controlled quantity fed back onto the state of the incident light. 
Unlike coherent perfect absorption \cite{Chong}, which relies on the spatial interference of counter-propagating driving fields, and active metamaterial schemes \cite{JGu, Tang2026}, which rely on material preprocessing and external optical pumping, this work achieves control over light absorption through quantum interference between the intrinsic transition channels of the material, constituting a complementary approach at the mechanism level.

\section{conclusion}\label{sec4}
In conclusion, through numerical simulations, we investigated the quantum interference between one- and two-photon pathways in monolayer hBN driven by an ultrafast resonant two-color field.
In the valley system, we demonstrated the complete suppression and enhancement of coherent optical absorption without material preprocessing, while simultaneously achieving valley selection and multiplexing.
Our first key conclusion is that information encoded in the optical phase can be coherently and simultaneously fanned out into the other distinct degrees of freedom---the valley polarization and the optical amplitude. 
This paradigm of coupled light-switching and valley-switching effectively decouples the two valley-encoded bits. 
Building on this, our second key conclusion is that the two control beams can independently address the two valley bits natively coexisting within the same atomic monolayer, enabling parallel storage and fan-out in both valley channels and thereby achieving temporal parallelism together with co-localized valley multiplexing. 
This intrinsic multiplexing at the Bloch-state level imposes no additional volume overhead: distinguishing the two valleys already requires a finite spatial extent in any valley-based device, and the present scheme does not increase this requirement. 
Instead, it doubles the information capacity within the same spatial footprint. 
It therefore relaxes the Heisenberg-type scaling constraint on capacity per unit volume, circumventing the additional spatial penalty that would otherwise accompany capacity doubling, and challenges the classical scaling paradigm historically tied to Moore's law.
Collectively, these findings establish a low-crosstalk, highly integrated architecture for two-bit logic gating and open a route toward low-power photonic and valleytronic devices, from all-optical demultiplexers to reconfigurable optical weight matrices.

\begin{acknowledgments}
We sincerely thank Prof. Xue-Bin Bian for his collaboration and support over the years.
This work is supported by the National Natural Science Foundation of China (Grant No. 12204492).
\end{acknowledgments}

\end{document}